\documentclass[twocolumn]{aastex631}

\usepackage{graphicx}
\usepackage{verbatim}
\usepackage{bm}
\usepackage{color}
\usepackage{amsmath}
\usepackage{amssymb}

\providecommand{\aap}{{Astron. Astrophys.}}

\providecommand{\apjs}{{Astrophys. J. Suppl.}}
\providecommand{\apjl}{{Astrophys. J. Lett.}}

\newcommand{\red}{}

\definecolor{lightpurple}{rgb}{0.58,0.30,0.85}
\newcommand{\purple}{}

\newcommand{\hostmedian}{134}
\newcommand{\hoststd}{88}

\AtBeginDocument{}

\usepackage{aas_macros}
\submitjournal{ApJ}
\shorttitle{FRBs as a Calibration Standard for Feedback}
\shortauthors{Wang et al.}

\begin{document}

\title{Fast Radio Bursts as a Calibration Standard for Feedback in Cosmological Simulations}

\author[0009-0003-9362-9851]{Megan Wang}
\affiliation{Department of Physics, Massachusetts Institute of Technology, 77 Massachusetts Avenue, Cambridge, MA 02139, USA}
\correspondingauthor{Megan Wang}
\email{myxwang@mit.edu}

\author[0000-0002-3980-815X]{Shion Andrew}
\affiliation{MIT Kavli Institute for Astrophysics and Space Research, Massachusetts Institute of Technology, 77 Massachusetts Avenue, Cambridge, MA 02139, USA}
\affiliation{Department of Physics, Massachusetts Institute of Technology, 77 Massachusetts Avenue, Cambridge, MA 02139, USA}

\author[0000-0002-1491-3738]{Haochen Wang}
\affiliation{MIT Kavli Institute for Astrophysics and Space Research, Massachusetts Institute of Technology, 77 Massachusetts Avenue, Cambridge, MA 02139, USA}
\affiliation{Department of Physics and Astronomy, University of Pennsylvania, 209 South 33rd Street, Philadelphia, PA 19104, USA}
\affiliation{School of Earth and Space Exploration, Arizona State University, 781 E. Terrace Mall, Tempe, AZ 85287, USA}

\author[0000-0003-4083-6390]{Ryan Raikman}
\affiliation{MIT Kavli Institute for Astrophysics and Space Research, Massachusetts Institute of Technology, 77 Massachusetts Avenue, Cambridge, MA 02139, USA}
\affiliation{Department of Physics, Massachusetts Institute of Technology, 77 Massachusetts Avenue, Cambridge, MA 02139, USA}

\author[0000-0002-1327-1921]{Josh Borrow}
\affiliation{Department of Physics and Astronomy, University of Pennsylvania, 209 South 33rd Street, Philadelphia, PA 19104, USA}

\author[0000-0002-4279-6946]{Kiyoshi W. Masui}
\affiliation{MIT Kavli Institute for Astrophysics and Space Research, Massachusetts Institute of Technology, 77 Massachusetts Avenue, Cambridge, MA 02139, USA}
\affiliation{Department of Physics, Massachusetts Institute of Technology, 77 Massachusetts Avenue, Cambridge, MA 02139, USA}

\begin{abstract}
Feedback from supernovae and active galactic nuclei (AGN) is the dominant astrophysical uncertainty in cosmological hydrodynamical
simulations, and is modeled with sub-grid prescriptions that must be
calibrated to observations.  Simulations are calibrated to a range of observables, of which the X-ray gas fractions of groups and clusters are the main standard for how feedback redistributes gas on large scales. While this has helped narrow the freedom of
feedback prescriptions considerably, feedback and its effect on the distribution of gas remain underconstrained, particularly beyond the halo mass range and radii that X-ray observations reach. We consider the cross-power spectrum between fast radio burst (FRB) dispersion measures and galaxy positions, $P_{eg}(k)$, measured in bins of galaxy halo mass and redshift, as an independent calibration observable for feedback in hydrodynamical galaxy formation simulations. We forecast its constraining power with the FLAMINGO suite, whose feedback variants were designed to span the current astrophysical uncertainty. We assume $10^4$ well-localized FRBs with redshifts at $z_f = 0.75$, a sample comparable in size and redshift to what CHORD and the DSA will deliver within the next several years. We cross-correlate this sample with foreground galaxies in haloes above $10^{12}$, $10^{13}$ and $10^{14}\,{\rm M}_\odot$, and use ray-traced mocks to quantify the expected precision of the measurement.
We find that every FLAMINGO variant that changes the gas content of groups is distinguished from the fiducial model at high significance. Within the next several years this
measurement can therefore collapse most of the range of gas fractions that the
FLAMINGO suite was designed to span, and become a new calibration standard for feedback at halo masses, radii and redshifts beyond the reach of current X-ray gas fractions.

\end{abstract}


\section{Introduction}
\label{sec:intro}
Feedback is a catch-all term for the processes by which stars and active galactic nuclei (AGN) interact with their surrounding gas through enrichment, energy injection, and mass redistribution. Feedback sets the mass, temperature and spatial extent of the circumgalactic medium (CGM), regulates star formation, and redistributes baryons out to megaparsec scales. It is therefore a critical ingredient in models of galaxy evolution, large-scale structure, and precision cosmology. 

However, coming to a quantitative understanding of the physical consequences of feedback is exceptionally difficult. One reason for this is the complicated and diverse range of astrophysical processes involved. Another is the wide range of physical scales feedback spans; the accretion that powers AGN feedback operates on scales smaller than a parsec, and yet the effects of a single black hole can be felt over distances of megaparsecs. 

Currently, our best quantitative predictions of the consequences of feedback on galaxy evolution and large-scale structure rest largely on cosmological hydrodynamical simulations, which adopt ``sub-grid'' prescriptions that emulate the effects of these processes at the resolution scale.
 These prescriptions rely on effective models, so their free parameters cannot be derived directly from the underlying theory and must be calibrated against a chosen set of observables \citep{eagle_2015,Kugel_2023,Schaye_2026}. Historically, calibration targets have mostly been properties of the stellar component: the galaxy stellar mass function, galaxy sizes, and the black hole--stellar mass relation \citep{eagle_2015,Pillepich_2018,illustris_stars,simba_feedback}. However, stellar observables contain only a secondary record of feedback; the primary effect of feedback is not on stars, which account for less than ten percent of the cosmic baryon budget \citep{Tumlinson_2017}, but on the diffuse, warm-hot gas of the CGM and intergalactic medium. Models that reproduce the same stellar mass function can differ by factors of several in the baryon fraction of $10^{12}$--$10^{13}\,{\rm M}_\odot$ haloes \citep{McCarthy_2017,Wright_2024MNRAS}, leaving the gas content of haloes and the suppression of the matter power spectrum largely unconstrained by the calibration \citep{vanDaalen_2020,Salcido_2023}. 

Progress therefore requires calibrating to observables of the gas itself. The most mature such observable is the X-ray gas fraction of groups and clusters, which the BAHAMAS and FLAMINGO simulations adopt as a calibration target alongside the stellar mass function \citep{McCarthy_2017,Kugel_2023}. These measurements, however, are typically restricted to haloes above a few $10^{13}\,{\rm M}_\odot$, probe only the inner $\sim 0.5$--$1\,{\rm Mpc}$ of each halo where the X-ray emission measure is bright, and carry systematic uncertainties from hydrostatic mass bias and gas emissivity \citep{Eckert_2026}. Models consistent with the same X-ray gas fractions can also still differ in their predictions on how much gas feedback redistributes and its spatial extent \citep{Ondaro_Mallea_2025}.

This is further complicated by growing tension among the gas observables themselves. The X-ray gas fractions to which simulations have been calibrated come from X-ray-selected samples, whereas eROSITA stacks of optically selected groups yield systematically lower gas fractions at group masses \citep{Popesso_2026,Siegel_2025}. Stacked kinematic Sunyaev--Zeldovich (kSZ) profiles of BOSS and DESI galaxies measured with ACT \citep{Schaan_2021,Hadzhiyska_2024,RiedGuachalla_2025} side with the latter: simulations calibrated to the X-ray-selected gas fractions are strongly disfavored by the kSZ data, and only their strongest-feedback variants reproduce the signal \citep{McCarthy_2025,Siegel_2025,Bigwood_2025}. Whether this reflects selection effects in the X-ray samples, systematics in the kSZ stacks, or both is not yet settled \citep{Popesso_2025,Eckert_2026,Ondaro_Mallea_2026}. Future simulations therefore will need additional calibration observables, ideally with systematics independent of those above, and may have to be calibrated against several at once.

Fast radio bursts (FRBs) can provide an additional standard for the extragalactic distribution of gas via their dispersion measures (DM), which are linear in the electron density and independent of gas temperature and metallicity \citep{2014ApJ...780L..33M, 2015PhRvL.115l1301M}. More than 90 percent of the baryons at low redshift ($z<1$) are ionized, so free electrons trace nearly the entire baryon budget \citep{Tumlinson_2017,Macquart_2020}. In particular, cross-correlating dispersion measurements on foreground galaxy locations provides a measurement of the mean electron profile around galaxies of a given mass that is strongly sensitive to feedback \citep{2019PhRvD.100j3532M,Shirasaki_2022,sharma2025probingbaryonicfeedbackcosmology,Wayland_2026,raikman2026frbgalaxyoverdensitycrosscorrelationstatistic,haruki_aug,haruki_nov} and is robust to the selection effects and astrophysical FRB contributions that complicate one-point DM statistics \citep{cheng_2025}. The potential of the galaxy-DM cross correlation measurement as a feedback probe has already been recognized observationally with detections using existing FRB data emerging at the $\sim 5\sigma$ level \citep{Connor_2022,hussaini2025correlationfrbdispersionmeasure,
wang2025measurementdispersionunicodex2013galaxycrosspowerspectrum,shirasaki2026crosscorrelatinggalaxiescosmicdispersion,mccarty2026newmeasurementfrbdmgalaxy,sharma_2026_cat2}.

With upcoming facilities such as CHORD and the DSA expected to deliver of order $10^4$ FRBs localized to their host galaxies within the next several years \citep{CHORD_2019,dsa}, the FRB DM-galaxy cross correlation signal will be able to rapidly reach the statistical precision needed to distinguish feedback models that differ at the level of current simulation disagreements. 

The goal of this paper is to provide a quantitative estimate of how much additional constraining power on feedback a near-future FRB survey will be able to provide cosmological simulations beyond the observables to which they are currently calibrated. We do this with the FLAMINGO suite, which uses X-ray gas fractions and galaxy stellar mass functions to calibrate its subgrid feedback parameters. The remainder of this paper is organized as follows. Section~\ref{sec:measurement} describes the motivation  for the proposed measurement: a sample of FRBs with known redshifts cross-correlated with halo-mass-selected galaxies in foreground redshift shells. Section~\ref{sec:forecasts} introduces the FLAMINGO variants, derives realistic uncertainties by ray tracing through the simulations rather than assuming Gaussian errors, and describes the forecast survey. We present and discuss the forecast results in Section~\ref{sec:results} and conclude in Section~\ref{sec:conclusion}.

\section{The electron--galaxy power spectrum as a calibration target}
\label{sec:measurement}
Here we explain the particular measurement choice of the DM-galaxy cross correlation and the reasoning behind selecting it as the FRB observable to which feedback prescriptions in hydrodynamical simulations should be calibrated. 
\subsection{FRB DM-Galaxy cross correlation}
Cross-correlating FRB dispersion measures with foreground galaxy positions
measures the mean electron profile around any chosen galaxy sample, including electrons directly associated with the galaxy as well as clustered structure. This measurement was originally proposed by \citet{2019PhRvD.100j3532M}, its robustness to FRB
selection effects was examined by \citet{cheng_2025}, and it has also been detected
with existing samples in an effort to probe feedback \citep{Connor_2022,hussaini2025correlationfrbdispersionmeasure,wang2025measurementdispersionunicodex2013galaxycrosspowerspectrum,shirasaki2026crosscorrelatinggalaxiescosmicdispersion,mccarty2026newmeasurementfrbdmgalaxy,sharma_2026_cat2}. To orient the reader, we first provide a brief summary of the measurement before arguing why it is the best suited out of the FRB DM observables that have been proposed.

We consider a sample of FRBs localized to their host galaxies such that each burst
has a redshift $z_f$ in addition to its sky position $\hat{\boldsymbol{\theta}}$
and dispersion measure. The extragalactic DM of a burst is the free-electron
column density along its line of sight,
\begin{equation}
    \mathrm{DM}(\hat{\boldsymbol{\theta}}, z_f)
    = \int_0^{z_f} \frac{c\,dz}{H(z)}\, n_e(\hat{\boldsymbol{\theta}}, z)\,(1+z),
    \label{eq:dm}
\end{equation}
where $n_e$ is the comoving free-electron number density. Replacing $n_e$ by its
cosmic mean $\bar{n}_e(z)$ gives the expected DM at a given redshift,
$\overline{\mathrm{DM}}(z_f)$, the Macquart relation \citep{Macquart_2020}. We
define the DM perturbation of each burst as the residual about this mean,
\begin{equation}
    d(\hat{\boldsymbol{\theta}}, z_f)
    = \mathrm{DM}(\hat{\boldsymbol{\theta}}, z_f) - \overline{\mathrm{DM}}(z_f),
    \label{eq:dm_perturbation}
\end{equation}
which is the electron overdensity, weighted by $(1+z)$, projected along the line
of sight out to the burst. In practice $\overline{\mathrm{DM}}$ is estimated
from the mean of the FRB sample in each redshift bin, which removes the mean
host-galaxy contribution together with the cosmic mean. For a galaxy survey in
a redshift shell centered on $z_g < z_f$ we likewise define the projected galaxy
overdensity
$\delta g(\hat{\boldsymbol{\theta}}, z_g) = [n_g(\hat{\boldsymbol{\theta}}, z_g) -
\bar{n}_g(z_g)]/\bar{n}_g(z_g)$. The measurement we consider is the angular cross-power spectrum of these two
fields, $C_\ell^{Dg}(z_g)$. For a galaxy shell that is thin compared with the FRB
path, $C_\ell^{Dg}(z_g)$ can be trivially related to the three-dimensional
electron--galaxy cross-power spectrum at the shell redshift
\citep{2019PhRvD.100j3532M} via the Limber approximation as:
\begin{equation}
    C_\ell^{Dg}(z_g) = \frac{\bar{n}_e(z_g)\,(1+z_g)}{\chi_g^2}\,
    P_{eg}\!\left(k = \frac{\ell + 1/2}{\chi_g},\, z_g\right),
    \label{eq:cldg}
\end{equation}
where $\chi_g$ is the comoving distance to the shell.
\subsection{Advantages over other FRB DM statistics}
We can now consider the advantages of the DM--galaxy cross-correlation of localized FRBs over other FRB dispersion statistics and argue why it is the one to which feedback prescriptions in hydrodynamical simulations should be calibrated.

The first is that only electrons co-located with the galaxy shell contribute to $C_\ell^{Dg}$ given by Equation~\ref{eq:cldg} (tested explicitly by \citet{cheng_2025}), making the measurement extremely robust. Electrons elsewhere along the line of sight, including those in the FRB host galaxy, add variance to the measurement but do
not bias it, and the same is true of FRB survey selection effects that act
through these non-co-located electrons. This affords a significant advantage over related cross-correlation measurements. For example, with both the
DM--galaxy cross-correlation of unlocalized FRBs and the DM--lensing
cross-correlation\footnote{In principle the host contribution drops out of the
DM--lensing cross-correlation if the FRBs lie beyond the lensing source
galaxies, since the host then falls outside the lensing kernel. In practice
this is rarely the case given the observed FRB redshift distribution.}, the FRB host lies within the redshift range of the tracer field, so the host DM, and any selection effects acting on it, correlate with the tracer. Isolating the ``cosmic'' electron--tracer power spectrum then requires a model of the host DM distribution, which in turn rests on assumptions about the
plasma local to the FRB source (which has been shown in some FRB repeaters to evolve over time \citep{pandhi2026steadilydecliningdispersionmeasure}) and about the progenitor population (for which
there is growing evidence of being non-monolithic \citep{Hessels_2019,Bhandari_2023,Nimmo_2023}). One-point statistics of the DM--redshift relation \citep{medlock2025constrainingbaryonicfeedbackeffects} inherit the same limitations, relying on an adopted DM model to separate out the host, circumgalactic and intergalactic contributions.

\begin{figure}
    \centering
    \includegraphics[width=\columnwidth]{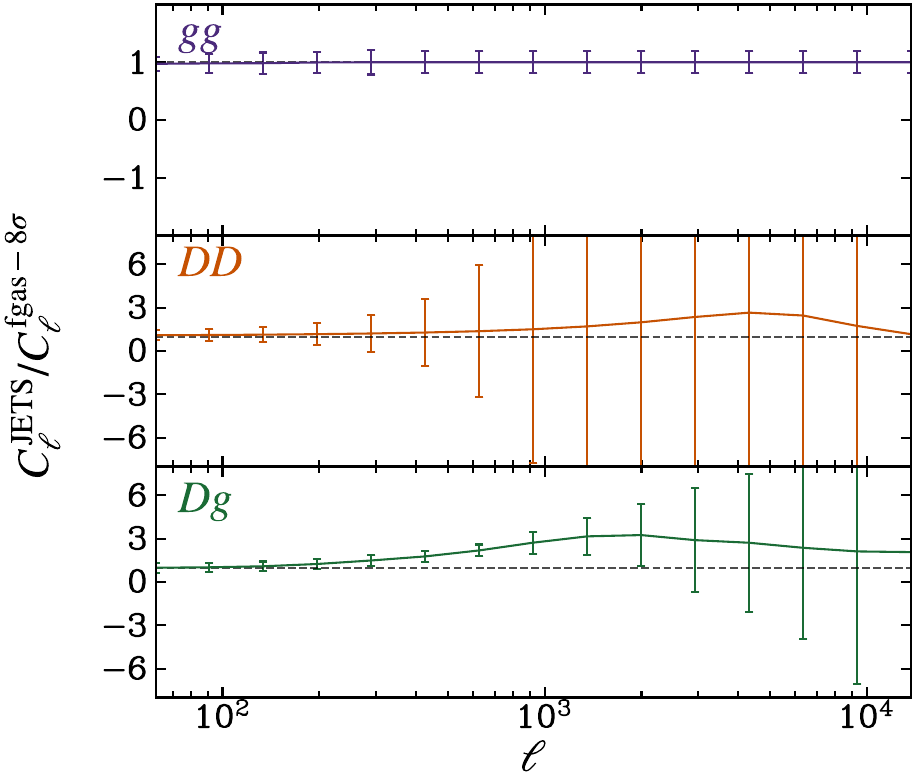}
    \caption{Ratios of angular power spectra between two example FLAMINGO feedback models, JETS and fgas$-8\sigma$, for the galaxy auto correlation (top), DM auto correlation (middle) and DM--galaxy cross correlation (bottom). Error bars are \red{the scatter across the 64 ray-traced patches (Section~\ref{sec:ray_tracing})} for the survey parameters of Section~\ref{sec:survey_parameters}, a galaxy shell at \red{$0.05 < z_g < 0.10$} and haloes of mass $M > 10^{13}\,{\rm M}_\odot$. The galaxy auto correlation has the smallest fractional error bars but no discriminating power on feedback. The DM auto correlation varies far more with feedback but is limited by \red{the sightline-to-sightline DM scatter of the finite FRB sample}. The DM--galaxy cross correlation combines the feedback sensitivity of the DM field with the dense sampling of the galaxy field and has the most discriminating power of the two-point statistics available from the two fields.}
    \label{fig:angular_power_spectra_ratios}

\end{figure}

Cross-correlating with galaxies also improves the signal-to-noise ratio relative to the DM auto-power spectrum. The DM field is highly sensitive to feedback, but even with the $10^4$--$10^5$ FRBs expected from upcoming surveys it will remain \red{dominated by the noise from the scatter in DM between sightlines, which averages down only as the number of FRBs grows}. As shown in Figure~\ref{fig:angular_power_spectra_ratios}, the galaxy field is much higher in signal-to-noise, but by itself is relatively insensitive to feedback. The DM-galaxy cross correlation allows the high signal-to-noise galaxy field to act as a matched filter that optimizes the feedback discriminating power each field alone can provide. While the DM auto-spectrum does carry significant discriminating power, it also contains the FRB host contribution. We therefore advocate using $C_\ell^{Dg}$ alone as the observable to which feedback is calibrated, because it is robust to bias from the host DM distribution. Furthermore, opportunities to cross-correlate FRB dispersion with different galaxy sub-samples could provide yet more
information. For example, AGN feedback is expected to dominate in the brightest cluster galaxies, whereas supernova feedback is expected to dominate in dwarf galaxies.

The DM--lensing cross-correlation, which probes the electron--matter power
spectrum $P_{em}$, has also been proposed as a feedback probe
\citep{Reischke_2026,Wayland_2026,Leung_2025}. It has two drawbacks relative to $P_{eg}$. Weak-lensing
convergence is measured at much lower signal to noise than a galaxy density
field, so reaching a given precision on the cross-spectrum requires many more
FRBs. More importantly, as discussed above, the FRB host contribution
correlates with the lensing field and must be modeled, whereas it drops out of $C_\ell^{Dg}$ in expectation.

Finally, we consider how a measured $P_{eg}$ should be compared with models. {Previous work has used $P_{eg}$ to constrain the feedback suppression of the matter power spectrum, $S(k) = P_{mm}^{\rm hydro}(k)/P_{mm}^{\rm DMO}(k)$ (where DMO denotes a dark-matter-only simulation), either through a halo-model fit that relates a parametrized gas profile to both $P_{eg}$ and $P_{mm}$ \citep{Shirasaki_2022,sharma2025probingbaryonicfeedbackcosmology,Wayland_2026}, or through a hybrid effective field theory description of the electron field that is valid on quasi-linear scales \citep{haruki_aug,haruki_nov,raikman2026hybrideffectivefieldtheory}. The first requires assuming a model for both the gas profile \citep[e.g.][]{baryonification} and the halo occupation of the galaxy sample. The second discards the nonlinear scales, $k \gtrsim 1.4\,{\rm Mpc}^{-1}$, where most of the discriminating power between feedback models lies (Section~\ref{sec:results}). We argue for a broader use of $P_{eg}$: as a direct calibration target for the feedback in hydrodynamical simulations, which are used for far more than predicting $S(k)$. For that purpose no intermediate model is needed, and the simulation itself is tested directly.} The electron--galaxy power spectrum can be readily measured in cosmological simulations, so observations and models can be compared directly, binned by galaxy sample and redshift, without discarding small-scale modes or incurring modeling errors in the translation to $P_{mm}$.

\section{Forecasts}
\label{sec:forecasts}
\subsection{The FLAMINGO simulations}
\label{sec:flamingo}
Our aim is to quantify how much constraining power $P_{eg}$ adds beyond the
observables to which feedback is already calibrated. This requires a set of
models that all reproduce the existing calibration data, but differ in the
freedom that data leave unconstrained, and that are simulated in volumes
large enough to predict $P_{eg}$ around group- and cluster-mass haloes. The FLAMINGO suite \citep{Schaye_2023,Kugel_2023} is well suited for this task, containing eight feedback variants in $(1\,{\rm Gpc})^3$ volumes run from identical initial conditions at fixed cosmology, each calibrated to reproduce the $z = 0$ galaxy stellar mass function and the X-ray gas fractions within groups and clusters at $z \lesssim 0.3$ \citep{Kugel_2023}. All feedback variants adopt the fiducial FLAMINGO cosmology, a flat $\Lambda$CDM model with parameter values from the Dark Energy Survey Year 3 analysis combined with external constraints \citep{Abbott_2022,Schaye_2023}.

The FLAMINGO variants span that freedom in two ways. The thermal variants are
recalibrated after shifting the gas fractions (``fgas'') and/or the stellar mass distributions (``M$^*$'') by a fixed number of standard deviations away from their observed quantities. The shifts are multiples of the error bars on the calibration data, chosen so that the variants span the observational uncertainties and provide conservative estimates of the possible effects of feedback \citep{Schaye_2023}. The two JETS variants replace thermal heating of the gas around the
black hole with kinetic kicks along its spin axis, representing collimated
outflows from radiatively inefficient accretion rather than the winds of thin
disks \citep{Kugel_2023}; one is calibrated to the fiducial targets and the
other to the fgas$-4\sigma$ targets ($4\sigma$ below the observed gas fractions), so each has a thermal counterpart
calibrated to identical data. Differences between models calibrated to the same data can therefore only be resolved with a new calibration observable. 

We also note that these variants understate the true uncertainty on feedback,
and hence our forecasts understate the improvement the measurement can bring to feedback models in hydrodynamical simulations. The calibration data constrain only $z \lesssim 0.3$ and haloes above $\sim 10^{13.5}\,{\rm M}_\odot$, so the redshift evolution of feedback
and its behavior in lower-mass haloes are inherited from the form of the sub-grid
model rather than from data \citep{Kugel_2023,Schaye_2023}.

\subsection{Power spectra}
\label{sec:power_spectra}
We measure $P_{ee}$, $P_{gg}$ and $P_{eg}$ directly from the FLAMINGO
snapshots of the fiducial model and each feedback variant in the
$(1\,{\rm Gpc})^3$ volume at $z = 0$, 0.5, 1, 2 and 3. The free-electron
field computed in the simulation includes all diffuse ionized gas and excludes electrons locked in stars and neutral gas. The galaxy field is the number density of haloes in the
simulation halo catalog above a threshold in halo mass (see Section~\ref{sec:survey_parameters}). The power spectra were measured with the standard folding technique \citep{Jenkins_1998,swiftsimio,borrow2021projectingsphparticlesadaptive} to cover a broad range of physical scales ($k \sim 0.01$--$100\,{\rm Mpc}^{-1}$), following \citet{Leung_2025} and \citet{Andrew_2026}.

\subsection{Power spectra error bars}
\label{sec:ray_tracing}
If the galaxy and electron fields were purely Gaussian and observed with no window function, the uncertainty on $C_\ell^{Dg}$ could be modeled as \citep{2019PhRvD.100j3532M}
\begin{equation}
    \sigma^2\!\left(C_\ell^{Dg}\right) = \frac{\left(C_\ell^{DD} + N^{DD}\right)\left(C_\ell^{gg} + N^{gg}\right) + \left(C_\ell^{Dg}\right)^2}{(2\ell+1)\,f_{\rm sky}\,\Delta\ell},
    \label{eq:cldg_err}
\end{equation}
where $f_{\rm sky}$ is the sky fraction and $\Delta\ell$ the band width. The two noise terms are the galaxy shot noise $N^{gg} = 1/\bar{n}_g$, with $\bar{n}_g$ the number of galaxies per steradian, and its DM analog $N^{DD} = \sigma_{\rm DM}^2/\bar{n}_{\rm FRB}$, where $\bar{n}_{\rm FRB}$ is the number of bursts per steradian and $\sigma_{\rm DM}$ is the standard deviation of the DM field as defined by Equation \ref{eq:dm_perturbation}. The error bars on $C_\ell$ can then be related to error bars on the power spectrum trivially via Equation~\ref{eq:cldg}.

{Previous forecasts of the DM--galaxy cross-correlation \citep{2019PhRvD.100j3532M,Shirasaki_2022,sharma2025probingbaryonicfeedbackcosmology,Wayland_2026,haruki_nov} have relied on this Gaussian expression, or on a Fisher matrix built from it}. However, this neglects the non-Gaussianity of the cosmic electron and galaxy fields, which is largest on the scales where feedback leaves its imprint. To obtain realistic uncertainties we follow the methodology in \citet{cheng_2025}, where we measure the \red{scatter} of $C_\ell^{Dg}$ across mock surveys built from the $(2.8\,{\rm Gpc})^3$ FLAMINGO lightcone \citep{Schaye_2023} run of the fiducial model over different patches of the sky using the FLAMINGO-provided HEALPix maps of the dispersion measure in shells of width $\Delta z = 0.05$. We build galaxy maps (see Section~\ref{sec:survey_parameters}) in shells $z_g$ from the light-cone halo catalog onto the same grid, cross-correlate the two fields to obtain $C_\ell^{Dg}$, and \red{estimate the uncertainty from the scatter across the 64 patches}. The patches are eight octants of the sky, each matching the $f_{\rm sky} = 1/8$ footprint of the forecast survey, seen from each of the eight observer positions at which FLAMINGO generates lightcones within the $2.8\,{\rm Gpc}$ box \citep{Schaye_2023}.\footnote{We verified that the scatter among the eight octants of a single observer matches that across all 64 patches\red{.}} Following \citet{cheng_2025}, we treat the patches as independent realizations, and we have verified that the correlation between the band powers of different patches is consistent with zero.

However, the band powers within a patch are not independent of one another due to non-Gaussianity, a well-known effect that grows toward small scales \citep{Meiksin_1999}. We therefore estimate the full covariance of the band powers from the patches \citep[see also e.g.][]{Sato_2009}. For each galaxy sample and slice,
\begin{equation}
    {\rm Cov}_{bb'}(z_g) = \frac{1}{N_p - 1}\sum_{p=1}^{N_p}\left[\hat{C}_b^{(p)} - \bar{C}_b\right]\left[\hat{C}_{b'}^{(p)} - \bar{C}_{b'}\right],
    \label{eq:cov}
\end{equation}
where $\hat{C}_b^{(p)}$ is $C_\ell^{Dg}$ measured in band $b$ of patch $p$ and $\bar{C}_b$ is its mean over the $N_p = 64$ patches. Finally, we treat the non-overlapping galaxy redshift slices as independent, and have verified that the correlation between the band powers of different slices is consistent with zero. Because the covariance of a single slice estimated from 64 patches is noisy, the forecasts of Section~\ref{sec:results} use a smoothed estimate, ${\rm Cov}_{bb'}(z_g) = \sigma_b(z_g)\,\sigma_{b'}(z_g)\,\bar{\rho}_{bb'}$, where $\sigma_b(z_g)$ is the Gaussian error of Equation~\ref{eq:cldg_err} scaled by the ratio of the ray-traced to the Gaussian error in band $b$ averaged over the galaxy slices, and $\bar{\rho}_{bb'}$ is the correlation matrix of the band powers averaged over the slices.

\begin{figure}
    \centering
    \includegraphics[width=\columnwidth]{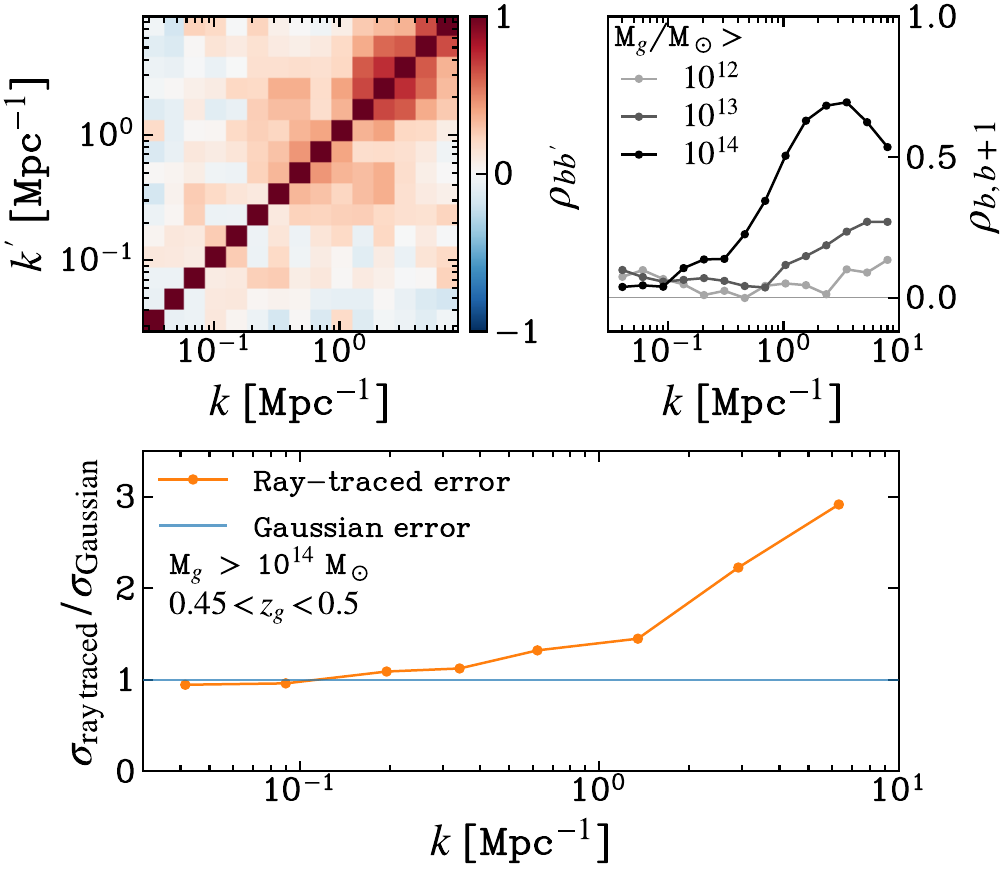}
    \caption{
        \red{Non-Gaussian contributions to the covariance of $P_{eg}$, measured from the 64 ray-traced patches and compared with the expectation for Gaussian fields.}
         To test the non-Gaussianity of the electron and galaxy fields themselves, we omit the FRB DM host contribution and simulate $2\times10^5$ FRBs with survey parameters otherwise identical to those of Section~\ref{sec:survey_parameters}. {The top left and bottom panels are for $0.45 < z_g < 0.5$, although the results are not strongly dependent on redshift.} {Top left: correlation matrix of the band powers of this shell measured from the 64 patches for haloes of mass $M > 10^{14}\,{\rm M}_\odot$. The band powers are close to uncorrelated on large scales and become positively correlated at $k \gtrsim 1\,{\rm Mpc}^{-1}$. Top right: correlation between adjacent bands for all three halo mass thresholds, averaged at fixed $k$ over the redshift slices. The correlation grows toward small scales and with halo mass.} Bottom: ratio of the ray-traced to the Gaussian error for $M > 10^{14}\,{\rm M}_\odot$ galaxies, which rises from unity on the largest scales to about three at $k \sim 6\,{\rm Mpc}^{-1}$, showing that the fields are strongly non-Gaussian on the scales where feedback matters most (see Figure~\ref{fig:cum_peg_chi2}).
    }
    \label{fig:gaussian_vs_mc_error}
\end{figure}

Figure~\ref{fig:gaussian_vs_mc_error} compares the diagonal of the ray-traced covariance matrix ($\sigma_b = \sqrt{{\rm Cov}_{bb}}$) to the analytic Gaussian expectation given by Equation~\ref{eq:cldg_err}, where we find that the Gaussian formula underestimates the true uncertainty by a factor of $\sim$2--3 on small ($k > 2\,{\rm Mpc}^{-1}$) scales where feedback is expected to matter the most. We also note that the non-Gaussianity of the electron and galaxy fields suggests that a two-point statistic does not extract all the information they hold on feedback; more informative summaries of the DM and galaxy fields using higher-order statistics \citep{Wilson_2012,Bhattacharya_2012} likely exist, although we leave this to future work.

\subsection{Survey Parameters}
\label{sec:survey_parameters}

We consider a sample of $10^4$ FRBs localized to their host galaxies at $z_f = 0.75$ over a sky fraction $f_{\rm sky} = 1/8$, to reflect what next-generation FRB experiments such as CHORD and DSA are expected to deliver within the next several years \citep{CHORD_2019,dsa}. We model the host-galaxy contribution to the DM as a log-normal distribution with median $\hostmedian\,{\rm pc\,cm^{-3}}$ and standard deviation $\hoststd\,{\rm pc\,cm^{-3}}$ based on existing samples of localized FRBs \citep{connor2025gasrichcosmicwebrevealed}; this exact choice affects only the uncertainties we quote, and does not bias the expected signal. Those uncertainties could prove conservative or optimistic depending on how well the host contribution can be de-trended with observables uncorrelated with the foreground, such as the properties of the
host galaxy \citep[e.g.][]{marnoch2026relationshipfastradioburst}. Galaxies are taken in redshift shells of width $\Delta z_g = 0.05$ spanning $0.10 < z_g < 0.70$ and divided into three samples by host halo mass, $M > 10^{12}$, $10^{13}$ and $10^{14}\,{\rm M}_\odot$, containing \red{$6.8 \times 10^6$, $1.0 \times 10^6$ and $4.0 \times 10^4$} haloes respectively over the survey footprint. The thresholds are chosen to separate the regimes in which the
FLAMINGO variants differ: galaxy-scale haloes, groups and clusters. We use
thresholds rather than disjoint bins because a threshold mirrors how an
observational sample is selected, as everything above a stellar-mass or
luminosity limit. However, the steep halo mass function also makes the two
nearly equivalent, since each threshold sample is dominated by haloes
at the lower end of the mass bin. \purple{We also note that selecting haloes by mass is an idealization available only in simulations, and we use it here for convenience. In practice, the measured quantity $P_{eg}$ would have to be compared with a mock sample in the hydrodynamical simulation carefully selected on the same observables, although this is relatively straightforward for nearly complete samples such as the DESI bright galaxies. Regardless, the galaxy auto-spectrum of the same sample, which is nearly insensitive to feedback (Fig.~\ref{fig:angular_power_spectra_ratios}), checks that the mock reproduces the clustering of the observed galaxies.}

We generate an FRB survey by drawing $N_{\rm FRB}$ haloes in the shell at $z_f$, with replacement and weighted by their star-formation rate, reading the DM at each position and adding a host contribution drawn from this log-normal distribution. The galaxy field is built from the lightcone halo catalog as the overdensity of central haloes above the mass threshold in the shell at $z_g$, additionally requiring an apparent magnitude $r < 23.4$ \citep{Dey_2019}. 

\begin{figure}
    \centering
    \includegraphics[width=\columnwidth,height=0.72\textheight,keepaspectratio]{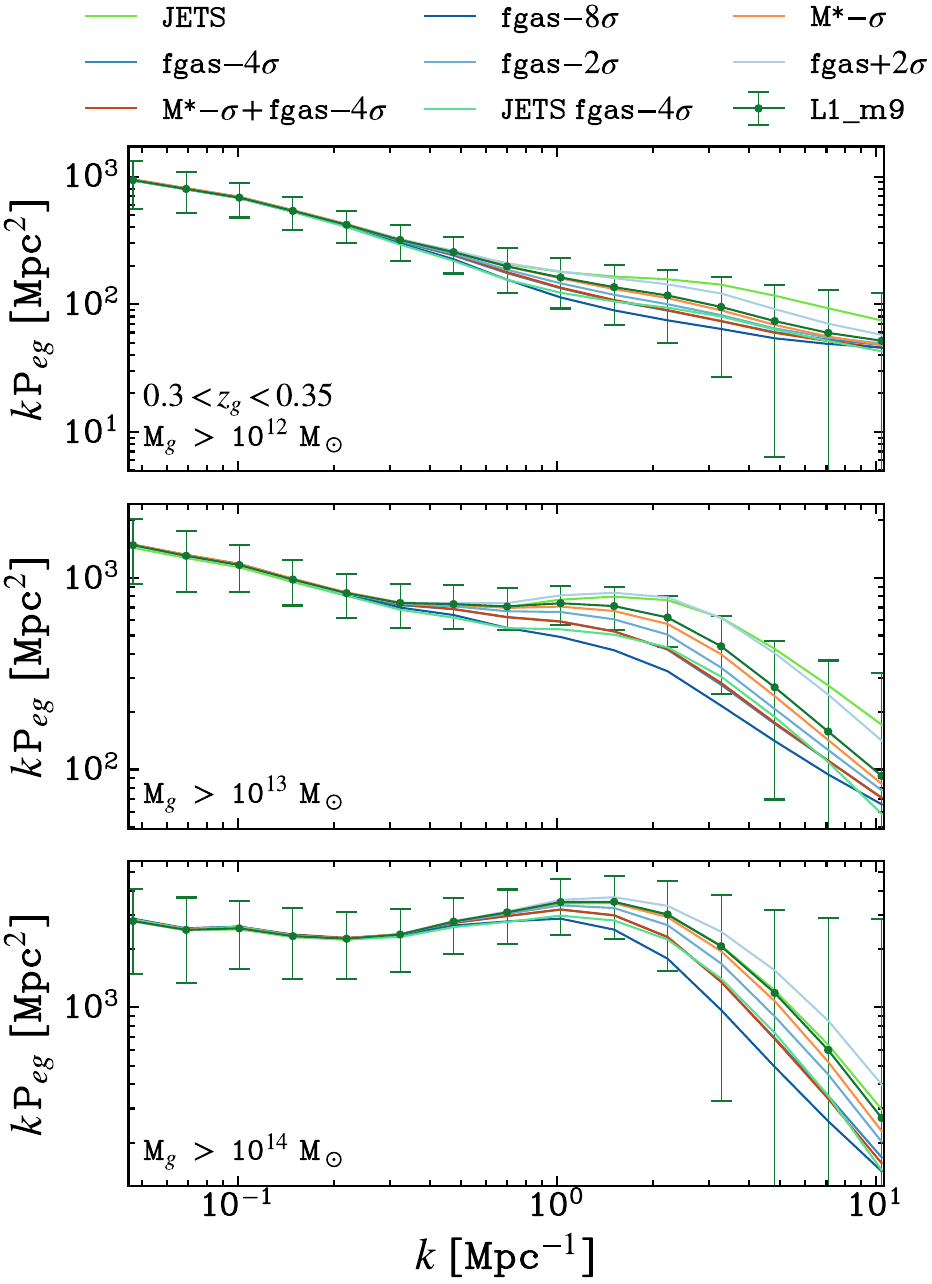}
    \caption{
        The electron galaxy cross-power spectrum for galaxies in haloes of mass $M > 10^{12}\,{\rm M}_\odot$ (top), $M > 10^{13}\,{\rm M}_\odot$ (middle), and $M > 10^{14}\,{\rm M}_\odot$ (bottom) for the survey parameters of Section~\ref{sec:survey_parameters} in the redshift slice $0.3 < z_g < 0.35$ across all FLAMINGO feedback variants. The fiducial feedback model with forecast error bars is shown in dark green. All variants agree on large scales and separate at $k \gtrsim 1\,{\rm Mpc}^{-1}$ in an order that follows their calibrated gas fractions, with the largest separation relative to the error bars in the group sample ($M > 10^{13}\,{\rm M}_\odot$).  
    }
    \label{fig:kpeg_all_feedback_models}
\end{figure}

\begin{figure}
    \centering
    \includegraphics[width=\columnwidth,height=0.72\textheight,keepaspectratio]{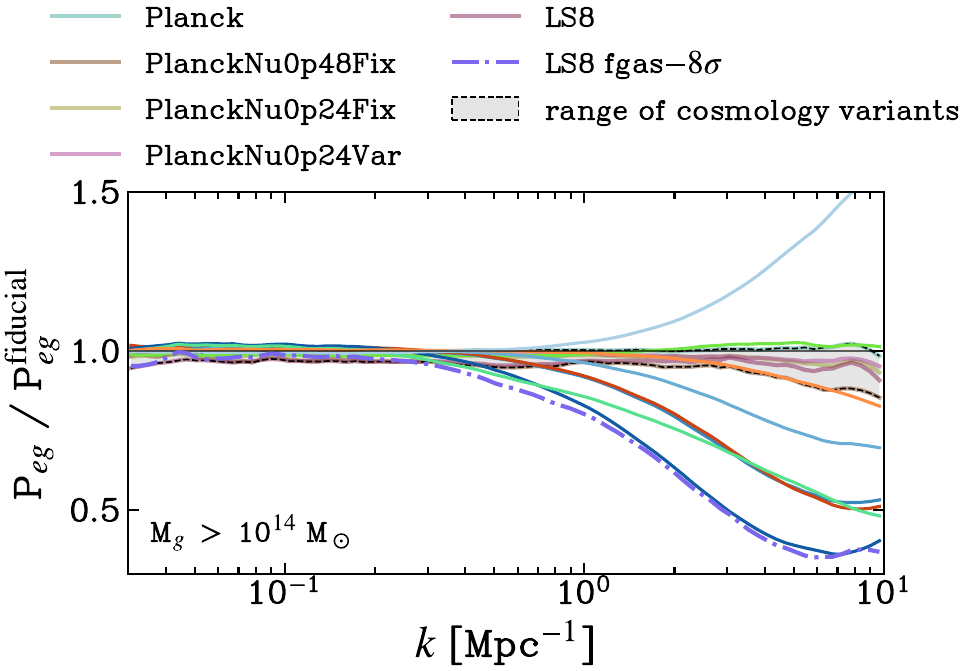}
    \caption{
        Effect of cosmology compared with feedback on $P_{eg}$ at $z = 0$ for haloes above $10^{14}\,{\rm M}_\odot$, the sample in which the spread of the cosmology variants is largest relative to that of the feedback variants. Feedback variants are shown in the colors of Fig.~\ref{fig:kpeg_all_feedback_models}, and are run in the fiducial FLAMINGO cosmology \citep{Abbott_2022,Schaye_2023}. All power spectra are divided by $P_{eg}$ for the fiducial cosmology and fiducial feedback variant. Cosmology variants (Section~\ref{sec:results}; \citealt{Schaye_2023,Elbers_2025,McCarthy_2025}) are run with the fiducial feedback calibration; the gray band and dashed outline span their range. The dash-dotted line shows the fgas$-8\sigma$ variant run in the low-$S_8$ lensing cosmology (LS8). The two feedback variants that fall within the cosmology range, M$^*-\sigma$ in every sample and JETS for the cluster sample, are also below the detection threshold of Fig.~\ref{fig:cum_peg_chi2}. At fixed feedback, cosmology changes $P_{eg}$ by far less than any feedback variant the survey can detect, and the response to feedback is itself nearly independent of cosmology.
    }
    \label{fig:cosmology_vs_feedback}
\end{figure}

\begin{figure}
    \centering
    \includegraphics[width=\columnwidth,height=0.72\textheight,keepaspectratio]{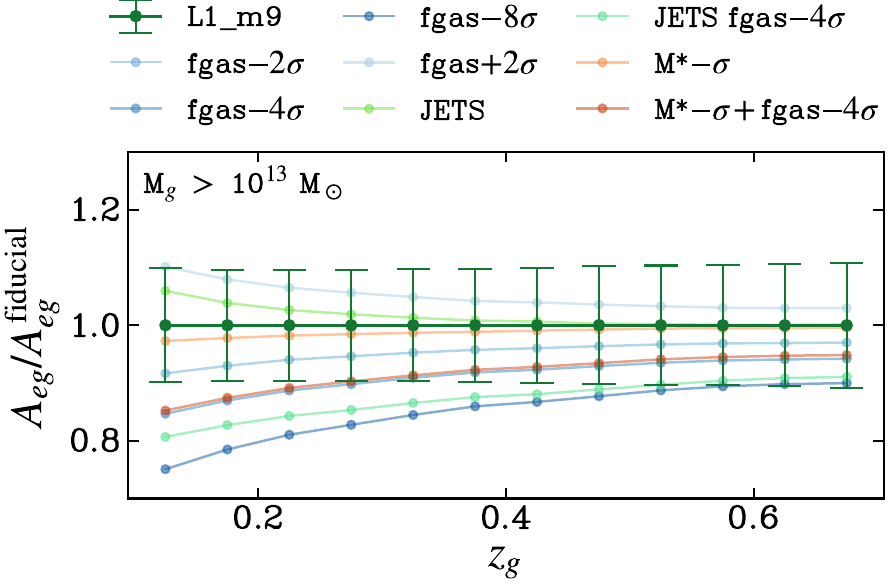}
    \caption{
        Illustration of the constraining power of each galaxy redshift slice. For every slice $z_g$ and feedback variant, the band powers of
        the electron galaxy cross-power spectrum are collapsed over all scales into a single amplitude $A$, the factor
        by which the fiducial spectrum must be scaled to best fit the variant's band powers given their \red{covariance. This is
        the generalized least-squares amplitude,
        $A = \sum_{b,b'} f_b\,{\rm Cov}^{-1}_{bb'}\,p_{b'} \big/ \sum_{b,b'} f_b\,{\rm Cov}^{-1}_{bb'}\,f_{b'}$, where
        $f_b$ and $p_b$ are the band powers of the fiducial model and of the variant and ${\rm Cov}_{bb'}$ is the smoothed covariance of the slice (Section~\ref{sec:ray_tracing}),} so that the bands with the highest signal-to-noise dominate
        rather than the largest scales, where $P_{eg}$ is largest and the variants agree. The error bar on the fiducial
        model is \red{$\sigma_A = (\sum_{b,b'} f_b\,{\rm Cov}^{-1}_{bb'}\,f_{b'})^{-1/2}$}. \red{The precision of each slice varies little with redshift, while the separation between variants narrows toward higher $z_g$.}
    }
    \label{fig:peg_amplitude}
\end{figure}

\begin{figure}
    \centering
    \includegraphics[width=\columnwidth,height=0.72\textheight,keepaspectratio]{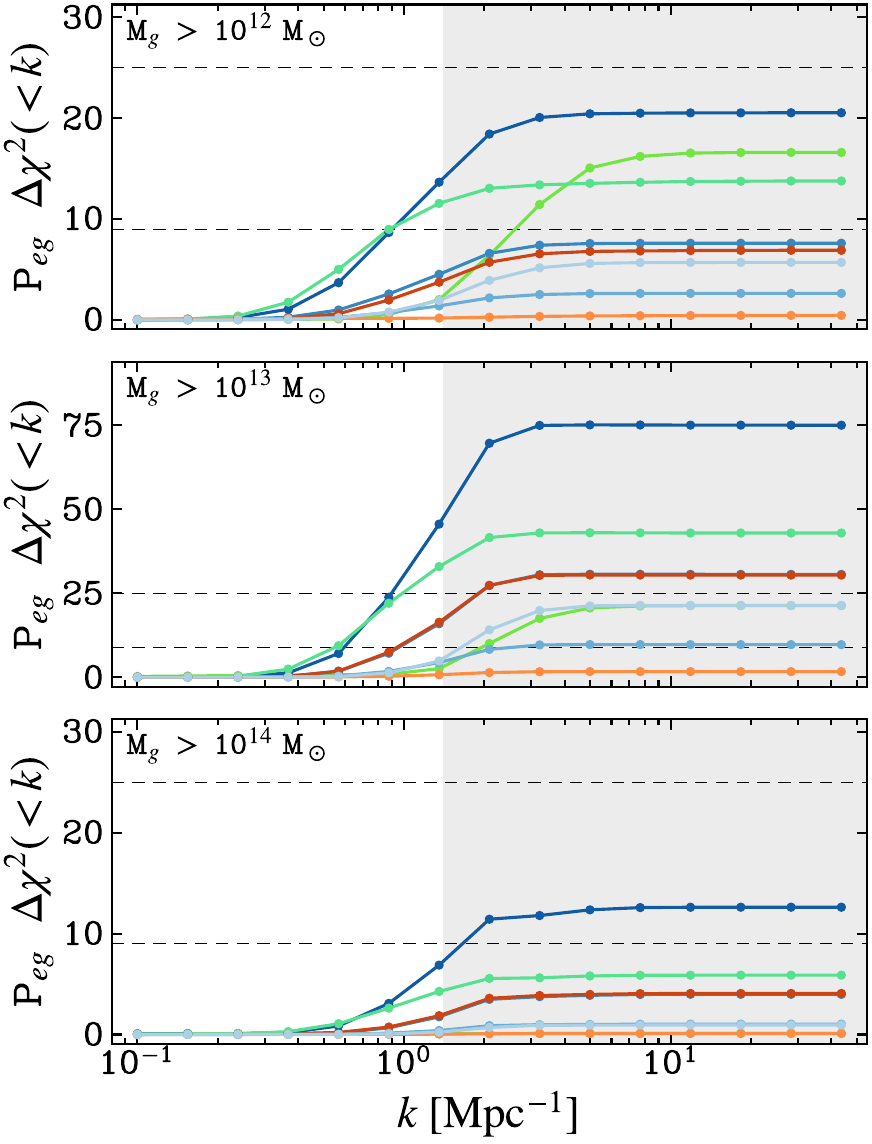}
    \caption{
        Cumulative $\Delta \chi^2$ between the fiducial FLAMINGO model and each feedback variant for the electron galaxy
        cross-power spectrum, summed over all scales larger than $k$\red{, including the covariance between band powers (Section~\ref{sec:ray_tracing})}, for the three halo mass thresholds of
        Fig.~\ref{fig:kpeg_all_feedback_models}, at a fixed cosmology \citep{Schaye_2023}; colors follow the legend of Fig.~\ref{fig:peg_amplitude}. The $\Delta \chi^2$ is summed over galaxy
        slices $0.10 < z_g < 0.70$ of width $\Delta z_g = 0.05$ for the survey described in Section~\ref{sec:survey_parameters}. The shaded region marks
        $k > 1.4\,{\rm Mpc}^{-1}$, beyond the smallest scale down to which the Pad\'e parametrization of the feedback
        response has been fit to hydrodynamical simulations \citep{haruki_nov}. \red{The dashed horizontal lines mark $\Delta\chi^2 = 9$ and $\Delta\chi^2 = 25$.} A $10^4$-FRB survey separates every variant that changes the group gas fractions from the fiducial model, most at more than $5\sigma$ (the \red{upper} dashed line), with the discriminating power concentrated at $1 \lesssim k \lesssim 3\,\mathrm{Mpc}^{-1}$.}
    \label{fig:cum_peg_chi2}
\end{figure}

\section{Results and Discussion}
\label{sec:results}
We consider $P_{eg}$ for the fiducial model and the eight feedback variants of
Section~\ref{sec:flamingo} with cosmology fixed throughout.

Figure~\ref{fig:kpeg_all_feedback_models} shows $P_{eg}$ for a redshift shell at $z_g=0.3$, where we find that on large
scales every variant agrees with the fiducial model. Below a few
Mpc the thermal variants separate, in an order that follows the cluster gas-fraction offset monotonically. The separation is largest for the group sample, where the energy the AGN supplies is comparable to the binding energy of the halo gas \citep{Le_Brun_2014,McCarthy_2010,pontzen2026limitsfeedbackactivegalactic}: in less massive haloes the black holes are too small to move much gas \citep{Bower_2016}, and in clusters the potential is deep enough that heated gas mostly remains within the halo.

Strictly, a constraint on feedback should be marginalized over cosmology, but the FLAMINGO suite varies cosmology in only a handful of discrete runs (Planck 2018, Planck with heavier neutrinos, and the low-$S_8$ lensing cosmology LS8; \citealt{Schaye_2023,Elbers_2025,McCarthy_2025}), so no joint covariance of cosmological and feedback parameters can be built from it. Figure~\ref{fig:cosmology_vs_feedback} shows that holding cosmology fixed is harmless at the precision of a $10^4$-FRB survey: at fixed feedback the cosmology variants change $P_{eg}$ at the percent level for $k < 3\,{\rm Mpc}^{-1}$ and by at most $\sim$10 percent at $k \sim 10\,{\rm Mpc}^{-1}$, whereas every feedback variant the survey can detect changes $P_{eg}$ by far more. The fgas$-8\sigma$ variant run in the LS8 cosmology lies on top of the same variant at the fiducial cosmology, so the response to feedback is itself largely cosmology independent.

Figure~\ref{fig:peg_amplitude} shows how the electron-galaxy cross correlation power is distributed in redshift. The precision of each slice is nearly independent of $z_g$, since the noise is dominated by the DM scatter per sightline, which for our simulated sample does not depend on the galaxy redshift. The offsets of the variants from the fiducial model decline toward higher $z_g$ because the feedback suppression is weaker at $z \sim 0.5$ than at $z = 0$. For the redshift range we are examining, this evolution occurs primarily at scales inside haloes ($k > 5\,{\rm Mpc}^{-1}$). This is expected on kinematic grounds, since gas moving at typical outflow velocities does not travel by more than a megaparsec between $z_g = 0.5$ and $z_g = 0.1$ and the gas distribution on larger scales has no time to change. In general, however, the redshift evolution predicted by FLAMINGO should not be interpreted as a known effect of feedback.  
FLAMINGO is calibrated to the $z = 0$ stellar mass
function and black hole masses and to cluster gas fractions at $z \lesssim
0.3$ \citep{Kugel_2023,Schaye_2023}, and the redshift evolution is a prediction of the simulation. Simulations do not yet agree on the redshift evolution of the impact of feedback \citep{Chisari_2019}, and observational constraints on it are very limited. The spread of
Figure~\ref{fig:peg_amplitude} across redshift is therefore a \emph{lower} bound on
the range of feedback parameter space an FRB DM-galaxy cross correlation measurement would confront.

Figure~\ref{fig:cum_peg_chi2} combines the redshift slices and shows the cumulative $\Delta\chi^2$ between each variant and the fiducial model accumulated as a function of scale. \red{For each variant $X$ we compute
\begin{equation}
    \Delta\chi^2_X = \sum_{z_g}\sum_{b,b'} d_{b}\,{\rm Cov}^{-1}_{bb'}(z_g)\,d_{b'},
    \label{eq:dchi2}
\end{equation}
where $d_b$ is the difference between band power $b$ of the variant and of the fiducial model in slice $z_g$ and ${\rm Cov}_{bb'}(z_g)$ is the covariance of Section~\ref{sec:ray_tracing}. We correct ${\rm Cov}^{-1}_{bb'}$ for the finite number of patches from which the averaged correlation matrix is estimated following \citet{Hartlap_2006}. Since each variant is a fixed alternative to the fiducial model with no free parameters, we quote the significance with which the two are distinguished as $\sqrt{\Delta\chi^2_X}$. The cumulative $\Delta\chi^2(<k)$ uses only the bands below $k$ in each slice and the corresponding block of the covariance.} We find that most of the discriminating information is contained between $1$ and $3\,{\rm Mpc}^{-1}$, beyond the $k \approx 1.4\,{\rm Mpc}^{-1}$ limit of current perturbative
treatments of the electron field. We also find that over the survey the group sample distinguishes every variant that
changes the gas fractions by $2\sigma$ or more in either direction at more than
$3\sigma$, with the extreme fgas$-8\sigma$ model excluded at more than
\red{$8\sigma$}. 

The JETS variant is also separable from the fiducial model at \red{more than $4\sigma$} in the group sample despite being calibrated to the same gas fractions and stellar masses. \purple{The two differ only in how the AGN energy is coupled to the gas \citep{Eckert_2021,pontzen2026limitsfeedbackactivegalactic}; collimated jets are less effective than thermal winds at expelling gas from groups, so the jet model retains more gas in haloes below the calibrated mass range \citep{Schaye_2023,Kugel_2023,Ondaro_Mallea_2025}. More broadly, this indicates that a measurement resolved in scale, halo mass and redshift, such as $P_{eg}$, could not just constrain the amount of gas it displaces, but also help distinguish between the underlying physical mechanisms by which feedback acts.}

\subsection{Comparison to other diffuse gas observables}
We now consider FRBs in comparison to other observables of diffuse gas that have been used or could be used in the future as calibration standards for hydrodynamical simulations, and make the case for why the measurement proposed here provides an additional complementary constraint. 
\subsubsection{X-ray}
On group and cluster scales, the most mature calibration observable for feedback is X-ray emission from hot gas, which has been used to estimate gas fractions and calibrate subgrid models of hydrodynamical simulations \citep{McCarthy_2017,Kugel_2023}. The main disadvantages of integrated gas fractions are that they have historically relied on hydrostatic masses, which are biased by tens of percent if not properly calibrated with weak-lensing masses \citep{Kugel_2023,grandis2024determiningbaryonimpactmatter}, and they do not contain detailed spatial information about the distribution of gas around each halo \citep{bucko2026baryonificationivconstrainingbaryonic}.  Stacked X-ray profiles around stellar-mass-selected central galaxies \citep{Comparat_2022} circumvent these issues and are the closest (real-space) X-ray analogs of the DM--galaxy cross correlation measurement we propose. 

Regardless of the exact statistic used, however, because X-ray emissivity scales as the square of the electron density and depends on the temperature and metallicity of the gas, models of the clumping, the thermal structure, and chemical structure of the gas must be adopted. The current discrepancy between X-ray analyses
\citep[e.g.][versus \citealt{Eckert_2026}]{Popesso_2026} shows how strongly the inferred feedback strength depends on details of the analysis.  Moreover, because X-ray emissivity falls steeply with radius, X-ray measurements are largely confined to the inner regions of haloes \citep{Walker_2019} and to the group and cluster mass scales \citep{Eckert_2021,Kugel_2023}. Resolved X-ray profiles are therefore largely unavailable for lower-mass haloes and for feedback that acts beyond the X-ray-bright core.

The DM--galaxy cross-correlation is a powerful complementary measurement because it does not inherit these limitations. The DM is linear in the electron density, so no model of the temperature,
metallicity or clumping of the gas is needed to turn the measurement into a
gas distribution, and an electron in the diffuse outskirts of a halo counts
as much as one in its dense core. 
With well-localized FRBs at $z<1$, the measurement extends from $k \approx 0.05\,{\rm Mpc}^{-1}$ to $\sim 10\,{\rm Mpc}^{-1}$ and to any halo mass for which a photometric
galaxy catalog exists. 
Figure~\ref{fig:cum_peg_chi2} shows that $10^4$
localized bursts are sufficient to distinguish every FLAMINGO variant that
shifts the calibrated gas fraction by $2\sigma$ or more in haloes above
$10^{13}\,{\rm M}_\odot$ at more than $3\sigma$, and the most extreme variants in haloes above
$10^{12}\,{\rm M}_\odot$. Among the remaining systematic limitations are the DM-dependent selection effects on the FRB survey, which must be bounded or forward-modeled \citep{cheng_2025}.

\subsubsection{kSZ}
\label{sec:ksz}

The kSZ effect measures $\int n_e\,v_{\rm los}\,dl$ and provides the closest existing analog of the DM--galaxy cross-correlation: it is linear in the electron density and independent of temperature and metallicity. As such, stacked kSZ profiles around spectroscopic galaxies \citep{Schaan_2021,Amodeo_2021} have emerged as powerful measurements to constrain feedback \citep{Bigwood_2024,McCarthy_2025}. 

The line-of-sight velocity $v_{\rm los}$ can be separated from the desired gas profile via a squeezed bispectrum (limited to $k \gtrsim 1\,{\rm Mpc}^{-1}$) \citep{Smith_2018}, which factorizes into an electron-galaxy power spectrum and a velocity normalization coefficient that must be calibrated to simulations \citep{RiedGuachalla_2024,Hadzhiyska_2024b}. The factorization is only
approximate, however, and additional subtleties such as non-linear velocities, redshift-space distortions and satellite galaxies introduce scale-dependent corrections that can currently only be characterized in simulations
\citep{ondaromallea2026interpretingstackedkineticsz,Ondaro_Mallea_2026} or in perturbative treatments on quasi-linear scales \citep{raikman2026precisionkineticsunyaevzeldovichcosmology1}. In addition to having an upper limit on the largest scales accessible, current kSZ measurements are also constrained to $k \lesssim $few $\,{\rm Mpc}^{-1}$ by the CMB instrument beam \citep{naess2025atacamacosmologytelescopedr6}.

{There is also not yet a consensus on whether the strong, spatially extended feedback implied by current kSZ measurements reflects the true gas distribution. Stacks of BOSS and DESI galaxies in ACT maps \citep{Schaan_2021,Hadzhiyska_2024,RiedGuachalla_2025} find more extended gas than the fiducial FLAMINGO, BAHAMAS and FABLE models predict, while no current simulation reproduces the trend of the signal across the most massive stellar-mass bins \citep{McCarthy_2025,Bigwood_2025}. Whether this is a genuine preference for strong feedback or a systematic artifact is unresolved \citep{Siegel_2025,ondaromallea2026interpretingstackedkineticsz,Ondaro_Mallea_2026}.}

$P_{eg}$ as measured by FRBs needs no velocity reconstruction \citep{2019PhRvD.100j3532M} and therefore provides a valuable independent test of kSZ inferences. FRBs can also probe $0.05 \lesssim k \lesssim 10\,{\rm Mpc}^{-1}$ at $z<1$, limited only by the residual Milky Way DM structure at large scales \citep{wang2025measurementdispersionunicodex2013galaxycrosspowerspectrum} and by \red{the DM scatter per sightline} at small scales for bursts localized to their hosts. {FRBs also contain systematics of their own, and DM-dependent selection effects in particular must be well-characterized and forward modeled \citep{cheng_2025}}. The present disadvantage of FRBs relative to kSZ is largely statistical, with existing FRB samples yielding detections only at the $\sim 5\sigma$ level \citep{hussaini2025correlationfrbdispersionmeasure,mccarty2026newmeasurementfrbdmgalaxy}. However, the gap is expected to close within the next several years, with the number of localized bursts forecast to increase by two or more orders of magnitude \citep{CHORD_2019,dsa}, bringing the statistical precision on $P_{eg}$ (Section~\ref{sec:results}) to the level of current kSZ stacks on the same galaxy samples \citep{Qu_2026}.

\section{Conclusion}
\label{sec:conclusion}
We have argued that the cross-power spectrum between FRB dispersion measures
and galaxy positions, $P_{eg}(k)$, measured in bins of halo mass and
redshift, is an observable to which the sub-grid feedback of cosmological
hydrodynamical simulations can be calibrated, and we have forecast its
constraining power with the FLAMINGO suite and ray-traced mock surveys. With $10^4$ localized FRBs, the
measurement distinguishes every FLAMINGO variant that shifts the group gas
fraction from the fiducial model at more than $3\sigma$, and
excludes the fgas$-8\sigma$ model at more than \red{$8\sigma$}. The
information is concentrated at $1 \lesssim k \lesssim 3\,{\rm Mpc}^{-1}$ and
in the group sample ($M > 10^{13}\,{\rm M}_\odot$).

A central result of the ray tracing is that the dispersion measure and galaxy
fields are strongly non-Gaussian on exactly the scales where feedback leaves
its imprint: the Gaussian error formula underestimates the true uncertainty
on $P_{eg}$ by a factor of two to three for $k \gtrsim 2\,{\rm Mpc}^{-1}$.
This has two consequences. Forecasts and analyses of the DM--galaxy
cross-correlation must use a covariance that captures this non-Gaussianity rather than
one from Gaussian theory, and the two-point function cannot extract all the
information the fields contain. Identifying a higher-order statistic that recovers the information the power spectrum leaves behind and quantifying its robustness to various systematics is the most important open problem for this program, which we leave to future work.

The observational prospects for this measurement are nevertheless bright. CHORD and the DSA are expected to localize of order $10^4$ FRBs to their host galaxies within the next
several years \citep{CHORD_2019,dsa}. On that timescale $P_{eg}$
can become a calibration standard for feedback in hydrodynamical simulations,
covering the halo masses, radii and redshifts that X-ray gas fractions do not
reach and with systematics independent of both X-ray and kSZ measurements.

\section*{Acknowledgments}
K.W.M. is supported by NSF Grant No. 2510771. This work used the DiRAC@Durham
facility managed by the Institute for Computational
Cosmology on behalf of the STFC DiRAC HPC Facility (www.dirac.ac.uk). The equipment was funded
by BEIS capital funding via STFC capital grants
ST/K00042X/1, ST/P002293/1, ST/R002371/1 and
ST/S002502/1, Durham University and STFC operations
grant ST/R000832/1. DiRAC is part of the National eInfrastructure. Claude (Anthropic) was used as a writing and research tool throughout the preparation of this manuscript, including editing prose and managing references.

\bibliography{references}

\end{document}